\documentclass[twocolumn,twocolappendix]{aastex702}

\usepackage{bm}
\usepackage{mhchem}
\usepackage{hyperref}
\usepackage{amsmath}
\usepackage{amssymb}
\usepackage{graphicx,epstopdf}
\usepackage{epsfig}
\usepackage{color}

\usepackage{xcolor}
\usepackage{aas_macros}
\definecolor{lightgray}{rgb}{0.9,0.9,0.9}
\definecolor{lightergray}{rgb}{0.95,0.95,0.95}
\definecolor{lightblue}{rgb}{0.9,0.9,1}
\definecolor{lightgreen}{rgb}{0.9,1,0.9}

\def\gtaprx {\lower .1ex\hbox{\rlap{\raise .6ex\hbox{\hskip .3ex
	{\ifmmode{\scriptscriptstyle >}\else
		{$\scriptscriptstyle >$}\fi}}}
	\kern -.4ex{\ifmmode{\scriptscriptstyle \sim}\else
		{$\scriptscriptstyle\sim$}\fi}}}
\def\ltaprx {\lower .1ex\hbox{\rlap{\raise .6ex\hbox{\hskip .3ex
	{\ifmmode{\scriptscriptstyle <}\else
		{$\scriptscriptstyle <$}\fi}}}
	\kern -.4ex{\ifmmode{\scriptscriptstyle \sim}\else
		{$\scriptscriptstyle\sim$}\fi}}}

\newcommand{\cutt}[1]{\textcolor{blue}{}}

\newcommand{\Ms}{{\ensuremath{M_{\odot} }}}

\newcommand{\Zs}{\ensuremath{Z_\odot}}
\newcommand{\C}{{\ensuremath{^{12}\mathrm{C}}}}

\newcommand{\N}{{\ensuremath{^{14} \mathrm{N}}} }

\usepackage{physics}
\usepackage{comment}
\definecolor{smsZzero}{HTML}{D9D9D9}
\definecolor{smsZ5}{HTML}{CCEBC5}
\definecolor{smsZ4}{HTML}{B3CDE3}
\definecolor{smsZ3}{HTML}{FBB4AE}
\definecolor{smsZ2}{HTML}{DECBE4}

\shorttitle{Nitrogen Excesses in LRDs}
\shortauthors{Nandal et al.}

\begin{document}

\title{Enhanced N/O Ratios in Little Red Dots are from Supermassive Stars}

\correspondingauthor{Devesh Nandal}

\author[0000-0003-1927-4397]{Devesh Nandal}
\affiliation{Center for Astrophysics, Harvard and Smithsonian, 60 Garden St, Cambridge, MA 02138, USA}
\email{deveshnandal@yahoo.com}
    
\author[0000-0001-6646-2337]{Daniel J. Whalen}
\affiliation{Institute of Cosmology and Gravitation, Portsmouth University, Dennis Sciama Building, Portsmouth PO1 3FX}
\email{dwhalen1999@gmail.com}

\author[0000-0003-2480-0988]{Muhammad A. Latif}
\affiliation{Physics Department, College of Science, United Arab Emirates University, PO Box 15551, Al-Ain, UAE}
\email{latifne@gmail.com}

\author[0000-0001-5586-6950]{Alberto Torralba}
\affiliation{Institute of Science and Technology Austria (ISTA), Am Campus 1, 3400, Klosterneuburg, Austria}
\email{alberto.torralba@ista.ac.at}

\author[0000-0002-8686-8737]{Franz E. Bauer}
\affiliation{Instituto de Alta Investigaci{\'{o}}n, Universidad de Tarapac{\'{a}}, Casilla 7D, Arica, 1010000, Chile}
\email{fbauer@academicos.uta.cl}

\author[0000-0002-7924-3253]{Igor V. Chilingarian}
\affiliation{Center for Astrophysics, Harvard and Smithsonian, 60 Garden St, Cambridge, MA 02138, USA}
\email{igor.chilingarian@cfa.harvard.edu}

\author[0000-0002-0302-2577]{John Chisholm}
\affiliation{Department of Astronomy, The University of Texas at Austin, Austin, TX 78712, USA}
\affiliation{Cosmic Frontier Center, The University of Texas at Austin, Austin, TX 78712, USA} 
\email{chishom@austin.utexas.edu}

\author[0000-0003-4330-287X]{Abraham Loeb}
\affiliation{Center for Astrophysics, Harvard and Smithsonian, 60 Garden Street, Cambridge, MA 02138, USA}
\email{aloeb@cfa.harvard.edu}
\begin{abstract}

One of the most surprising discoveries by the {\em James Webb Space Telescope} to date are the 'Little Red Dots' (LRDs), an abundant population of bright compact galaxies at $z >$ 4 with unusual V-shaped spectra and little or no X-ray emission.  High N/O abundance ratios have now been discovered in some LRDs such as C3PO-46403, GN-2, GN-2004, and COLA1.  Recent success in explaining supersolar nitrogen abundances in other high-redshift galaxies such as GN-z11, CEERS 1019 and GS 3073 with supermassive primordial stars (SMSs) raises the question if they too may be the origin of the nitrogen excesses in LRDs.  Here we show with a comprehensive collation of 1083 stellar elemental yields from the literature that the high N/O ratios in C3PO-46403, GN-2, GN-2004, and COLA1 can only have come from SMSs with masses $>$ 500 \Ms, not asymptotic giant branch (AGB) stars, Wolf-Rayet (WR) stars, or classical massive stars, regardless of IMF.  This result firmly establishes at least some LRDs to be sites of SMS formation in the primordial Universe.  Our extensive library of stellar abundance yields can be used as a 'Rosetta Stone' to decipher the nature of stellar populations in high-redshift galaxies from their spectra in future studies.

\end{abstract}



\section{Introduction}

The unanticipated discovery by the {\em James Webb Space Telescope} ({\em JWST}) of the 'Little Red Dots' \citep[LRDs; e.g.,][]{Matthee2024,lrd2,Kocevski2025,lrd3}, compact (80 - 300 pc), bright galaxies at $4 < z < 8$ whose distinctive V-shaped spectra and high luminosities with little or no X-ray emission have defied conventional astrophysical interpretations.  Supermassive primordial stars \citep[SMSs;][]{hos13,tyr17,hle18b,herr23a, Chisholm2026,Kokorev2026Ashes} and direct-collapse black holes \citep[DCBHs; e.g.,][]{wf12,smidt18,wet20b,latif21a,latif22b} are now the leading contenders for the central engines of LRDs.  While SMSs that eject dense shells reproduce several spectral features of LRDs, their estimated 1 - 2 Myr lifetimes imply that they constitute only a small fraction of LRDs observed so far (\citealt{NandalLoeb2026,NandalBauer2026} - see also \citealt{sur18a,sur19a}).  Direct-collapse black holes (DCBHs) arising from the collapse of SMSs are persistent sources that last for tens of Myr \citep{jeon26,Rusakov2026,pac26} and their numbers to date are on par with the number density of DCBHs predicted by cosmological simulations \citep{hab16}.  DCBH host galaxies have now been shown to create BHs embedded in dense disks and compact massive stellar populations that together reproduce the spectra and morphologies of LRDs \citep{Lat26,Wh26}.

Several LRDs have been reported to show high N/O ratios \citep[e.g., A2744-45924, CANUCS-LRD-z8.6, CEERS-7902 and COLA1;][]{Labbe2024,Tripodi2025,Tang2025,TorralbaA27442026,Morishita2026,Papovich2026,Morel2026,Tang2026, TorralbaCOLA12026}, in tension with what local stellar populations can produce.  However, recent success with explaining supersolar nitrogen abundances in other high-redshift galaxies such as GN-z11, CEERS 1019 and GS 3073 \citep{bun23,sench24,lar23,ji24,Rusakov2026Nitrogen} with SMSs \citep{nan24c,Nandal2025, Ebihara2026} raises the question if they too may be the origin of the nitrogen excesses in LRDs. Here, we use a comprehensive collation of stellar elemental yields from the literature to determine if the nitrogen excesses in these LRDs require pollution by SMSs or can be explained by more conventional channels such as delayed enrichment by AGB stars, multiple episodes of WR or massive star formation \citep{Vink2023,kf24,riz25,thesan,Berg2026}, or proto-globular clusters \citep{Charbonnel2023, MarquesChaves2024,Ji2026}.  We present our yields and enrichment scenarios in Section 2, compare outcomes of these scenarios to observed abundances for the four LRDs in Section 3, and conclude in Section 4.

\section{Methods}
\label{sec:methods}

In this study we take 1 - 200 \Ms\ models to be classical stars, 200 - 1000 \Ms\ stars to be very massive stars (VMSs), and 10$^3$ - 10$^5$ \Ms\ stars to be SMSs.

\subsection{Stellar Model Library}

We compile published stellar elemental yields into a library for our abundance calculations, which contains 1,083 stars from 1 - 10$^5$ \Ms\ and 25 absolute metallicities from \(Z=0\) to \(Z=0.03\) together with 27 population-integrated cases.  Repeated snapshots and exports are combined while alternative endpoints or ejection cuts from the same progenitor count once. Table~\ref{tab:model-grids} summarizes the source grids and cites the papers from which they are taken, including their mass ranges, metallicities, rotation, endpoints, yields and mode of ejection.

\subsection{Abundance Ratios / SF Histories}

\begin{figure*}[t]
    \centering
    \includegraphics[width=\textwidth]{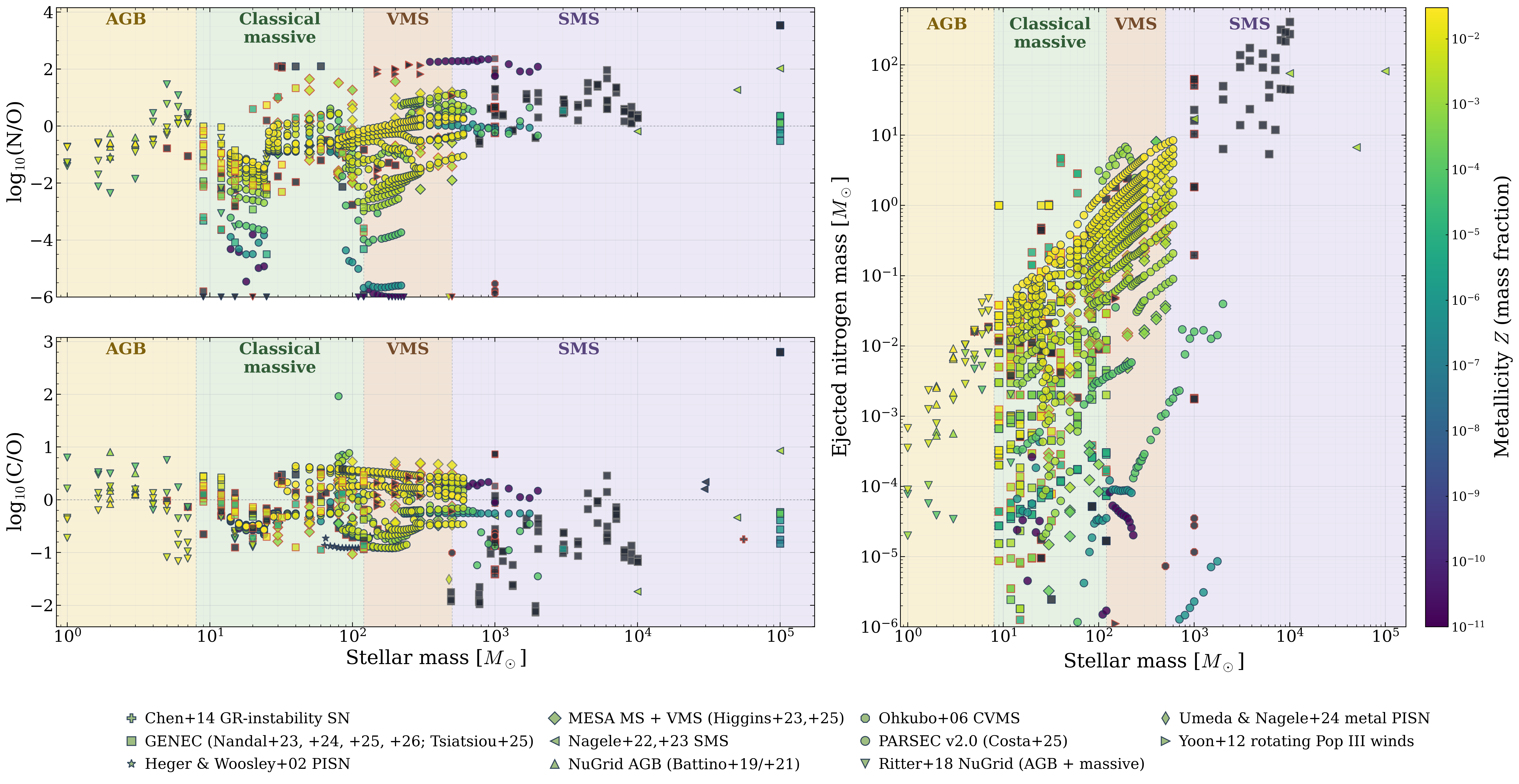}
    \caption{N/O and C/O abundance ratios (upper and lower left panels) for individual stars and their ejected nitrogen masses as a function of stellar mass (right panel).  
    }
    \label{fig:stellar_yields_comparison}
\end{figure*}

We sum isotope masses by element before converting to number abundances,
\begin{equation}
\log_{10}(X/Y)=\log_{10}\left[\frac{\sum_{i\in X}M_i/A_i}{\sum_{j\in Y}M_j/A_j}\right],
\label{eq:number-ratio}
\end{equation}
where $M_i$ and $A_i$ are the mass and mass numbers of isotope $i$. The CNO calculations take $A_{\rm C}=12$, $A_{\rm N}=14$, and $A_{\rm O}=16$.   

We follow the CNO enrichment of a single gas reservoir with \(10^7\,M_\odot\) of pristine gas, out of which \(10^6\,M_\odot\) of stars form.  We consider three star formation (SF) histories.  The first is a single starburst in which the stars all form at \(t=0\).  The second is extended SF in which equal masses of gas are coverted into stars at 0.25 Myr intervals over \(10\,\mathrm{Myr}\) and the third is two starbursts forming equal masses of stars at \(t=0\) and \(100\,\mathrm{Myr}\).  Two populations of stars form in the gas.  The first is a classical population with a Kroupa IMF from \(0.1\) to \(120\,M_\odot\) with CNO returns from the NuGrid and Ritter yield tables at \(Z=10^{-4}\).  The second is a massive component with (1) a VMS or SMS in which a rotating VMS ejects the outer 40\% of its mass or an SMS ejects 10\%, 50\% or all of its mass outside the CO core or (2) a mix of VMSs and SMSs taken from Halo A of the cosmological simulation by \citet{ret20}.  In the latter, Halo A is a pristine atomically-cooled halo in which 75 stars form with masses from \(491\) to \(6127\,M_\odot\). The 491 - 1000 \Ms\ stars are rotating SMS models with a 40\% mass cut and we estimate yields for stars above 1000 \Ms\ by interpolating across a Pop III SMS grid \citep{Nandal2026RotatingVMS,Nandal2025,NageleUmeda2023}.  

In mixed populations, \(5\%\) of the total stellar mass is assigned to the massive component in the first SF episode, whether it is one of the two starbursts or the first cohort of the extended SF, and the same mass is subtracted from the classical population.  This practice is consistent with SMSs typically forming first in a cosmological halo before less massive stars pollute pristine gas with metals and cause it to fracture on smaller mass scales \citep[see, e.g.,][]{pat23a}.  Ejecta are fully retained and mixed immediately into the gas with star formation removing gas at its current composition. The reservoir has no inflow or outflow. We follow its abundance history to \(600\,\mathrm{Myr}\) and cumulative coeval ejecta to \(1.5\,\mathrm{Gyr}\).  Later, we consider WR yields by integrating reconstructed gross Dray and Tout winds over a Kroupa IMF from lower mass limits of 50, 55, or $70\,M_\odot$ to $120\,M_\odot$, with a 10 Myr return delay \citep{DrayTout2003WR}.  We also consider N/O values for populations with other initial mass functions (IMFs) by integrating CNO ejecta weighted by $\phi(M)\propto M^{-\alpha}$ and normalized by the formed stellar mass, with $\alpha=2.35$, $1.70$, and $1.00$ for Salpeter, top heavy, and flat in log mass IMFs, respectively.  Yields are interpolated in \(\log M\) only within each grid's  tabulated mass range.

\section{Results}

\label{sec:results}

\begin{figure*}[t]
    \centering
    \includegraphics[width=\textwidth]{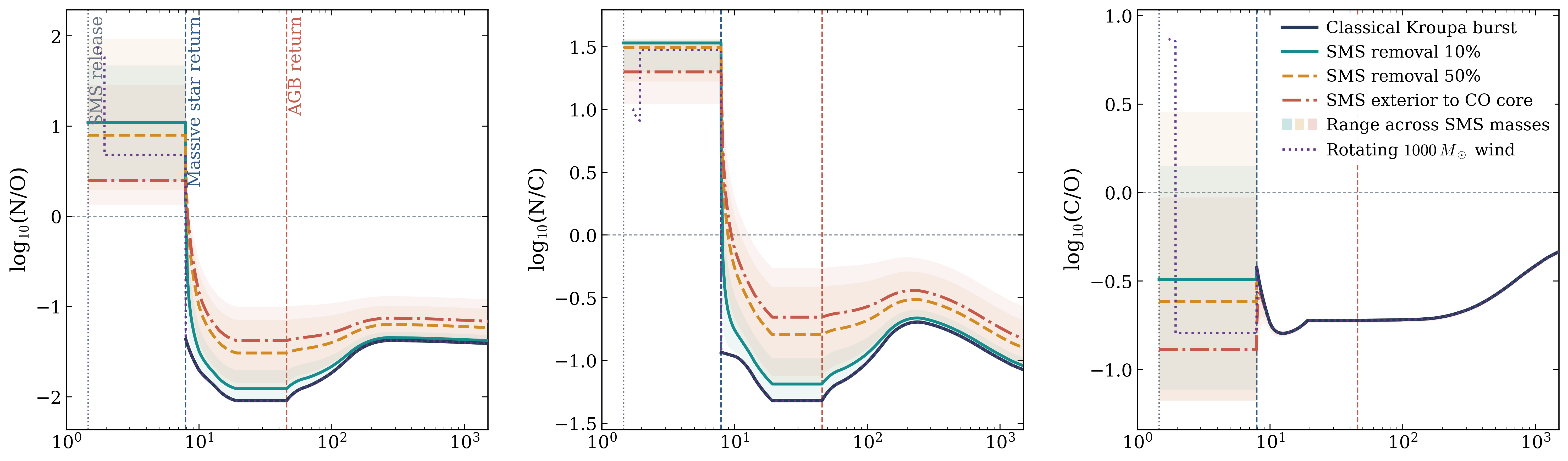}\par
    \vspace{-0.03in}
    \includegraphics[width=\textwidth]{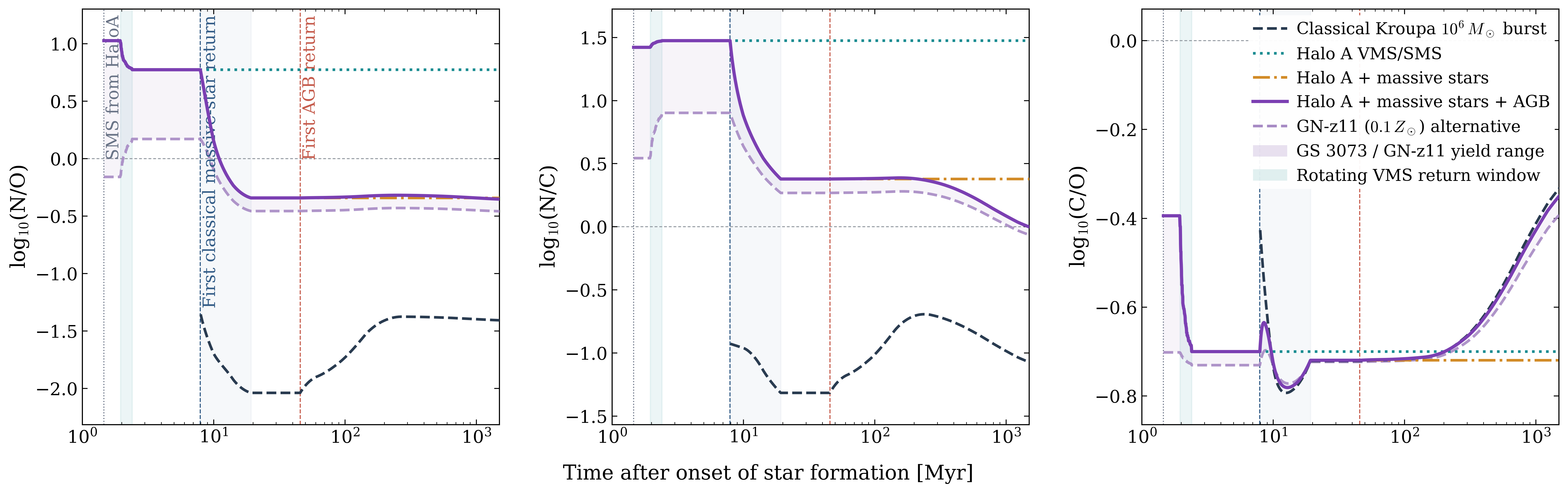}
    \caption{CNO number ratios for a single starburst.  The upper row shows a 5000 \Ms\ SMS and Kroupa populations for three SMS mass cuts: 10\% (solid green), 50\% (dashed orange) and all except the CO core (red dot-dashed).  The dotted purple line is for a rotating 1000 \Ms\ SMS with a wind instead of one of the mass losses above.  The bottom row shows CNO ratios for the massive Halo A component: Halo A VMS/SMS only (dotted cyan), Halo A $+$ classical Kroupa (dot-dashed orange), Halo A $+$ classical Kroupa and WR winds (solid purple), GN-z11 yields from the 0.1 \Zs\ models of \citet{Costa2025PARSEC} (dashed lavender), and just Kroupa (black dashed).  The lavender band shows observed ratios for GS 3073 and GN-z11 with their error bars, vertical lines mark the first SMS, massive star, and AGB returns, and pale cyan shading marks the rotating VMS return window.}
    \label{fig:burst_enrichment}
\end{figure*}

We first examine N/O ratios produced by individual stars and then N/O abundances for the mixed populations and star formation histories described above.  We then compare them to observations.

\subsection{Single Stars}

N/O and C/O abundance ratios for individual stars are shown in the left panels of Figure~\ref{fig:stellar_yields_comparison}.  The upper-left panel shows why N/O ratios of single stars cannot by themselves uniquely identify the enrichment channel of an entire population because \(3\,M_\odot\) AGB stars, \(\sim300\,M_\odot\) VM stars, SM stars above \(10^3\,M_\odot\), and classical massive stars can exhibit similar \(\log_{10}(\mathrm{N/O})\) values.  The lower left C/O panel provides an independent abundance diagnostic, while the right panel shows that similar ratios can correspond to very different nitrogen ejecta masses. Among stars with reported ejecta masses, the maximum nitrogen masses are \(4.7\times10^{-2}\,M_\odot\) for AGB stars, \(8.1\,M_\odot\) for VMSs, and \(81.4\,M_\odot\) for SMSs.  Thus, comparable N/O ratios can also arise from sources whose nitrogen yields differ by several orders of magnitude.

These yields depend on how efficiently newly synthesized nitrogen reaches the stellar surface.  SMS models are nearly fully convective, inducing rapid nitrogen transport from burning regions to the surface \citep{NandalRegan2024,Nandal2025, Nandal2026RotatingVMS}.  For a fiducial \(1000\,M_\odot\) model with \(R\simeq15\,\mathrm{AU}\), a convective speed of \(0.1\,\mathrm{km\,s^{-1}}\) gives a global crossing time \(t_{\rm mix}\sim R/v_{\rm conv}\simeq700\,\mathrm{yr}\), much less than its helium burning time of \(\sim2.4\times10^5\,\mathrm{yr}\). Classical massive stars instead have convective cores surrounded by radiative envelopes that nitrogen must cross before reaching the surface.  In a typical \(20\,M_\odot\) star with \(R=8 R_\odot\) and \(L=10^5L_\odot\), the Kelvin Helmholtz time \(t_{\rm KH}=GM^2/(RL)\simeq1.6\times10^4\,\mathrm{yr}\) while the Eddington-Sweet circulation time \(t_{\rm ES}\), an estimate of transport times through the radiative envelope due to rotation, \(\sim t_{\rm KH}(\Omega_{\rm crit}/\Omega)^2 = 1.6\,\mathrm{Myr}\) at \(\Omega/\Omega_{\rm crit}=0.1\) \citep{m09}.  Higher rotation rates can reduce this time, but at this rate \(t_{\rm ES}\) remains more than three orders of magnitude longer than the SMS convective crossing time. Convection thus causes SMSs to bring their large nitrogen yields to the surface on timescales shorter than helium burning to be blown away by winds. Figure~\ref{fig:stellar_yields_comparison} therefore shows that while AGB and SMS yields can reach high N/O ratios, SMSs return far more nitrogen by mass, with important consequences for the abundance ratios reached by stellar populations.

\subsection{Single Starburst VMS/SMS $+$ Kroupa}

The upper row of Figure~\ref{fig:burst_enrichment} shows cumulative N/O, N/C, and C/O ratios for a single 5000 \Ms\ SMS (the median mass of the 1000 - 10,000 \Ms\ stars considered in \citealt{Nandal2025}) added to a Kroupa population.  We also include a rotating 1000 \Ms\ star with winds, which provides an example with mass loss from first principles rather than arbitrary (but reasonable) mass cuts.  The bottom row shows N/O, N/C, and C/O ratios for the mixed Halo A and Kroupa components.  The first VMS and SMS ejecta arrive at 1.46 Myr, before classical massive stars begin returning oxygen at about 8 Myr.  Over this interval, N/O rises above zero in both rows, with the single SMS cases reaching median values of 1.04, 0.90, and 0.40 for the 10\%, 50\%, and CO core mass cuts. This early enhancement is a direct result of the large nitrogen mass in the SMS ejecta before the classical population has added its oxygen.

Oxygen from classical massive stars then dilutes the nitrogen excess, lowering N/O ratios in the single SMS cases to -1.91 to -1.38 by 20 Myr and those in the Halo A / Kroupa population to about -0.3. The N/C panels exhibit the same trends as classical ejecta add carbon and oxygen to the nitrogen-rich material, followed by a partial recovery when AGB stars begin to contribute. In the upper C/O panels, the SMS prescriptions converge as the classical population contributes an increasing fraction of the cumulative carbon and oxygen, while Halo A remains near \(\log_{10}(\mathrm{C/O})=-0.7\) through much of the intermediate phase.  AGB enrichment begins at 46 Myr after classical massive stars have established a large oxygen reservoir. Although a given AGB model does not eject much nitrogen, the AGB population eventually returns 3.7 times more nitrogen than classical massive stars. But the oxygen budget from massive stars is nearly ten times larger, so late nitrogen return by AGB stars only raises the classical population from \(\log_{10}(\mathrm{N/O})=-2.04\) to -1.41 by 1.5 Gyr.  In sum, \(\log_{10}(\mathrm{N/O})\) in the single SMS and Halo A populations first rise to or exceed zero because of SMS / VMS pollution. Classical massive stars then establish an oxygen reservoir before AGB enrichment begins, with nitrogen returns due to AGBs leaving the gas far below the original N/O ratios.  These tests reveal VMS/SMS ejecta to be the only viable route to high N/O in the gas.

\subsection{Comparison to Observations}

\begin{figure}[t]
    \centering
    \includegraphics[width=\columnwidth]{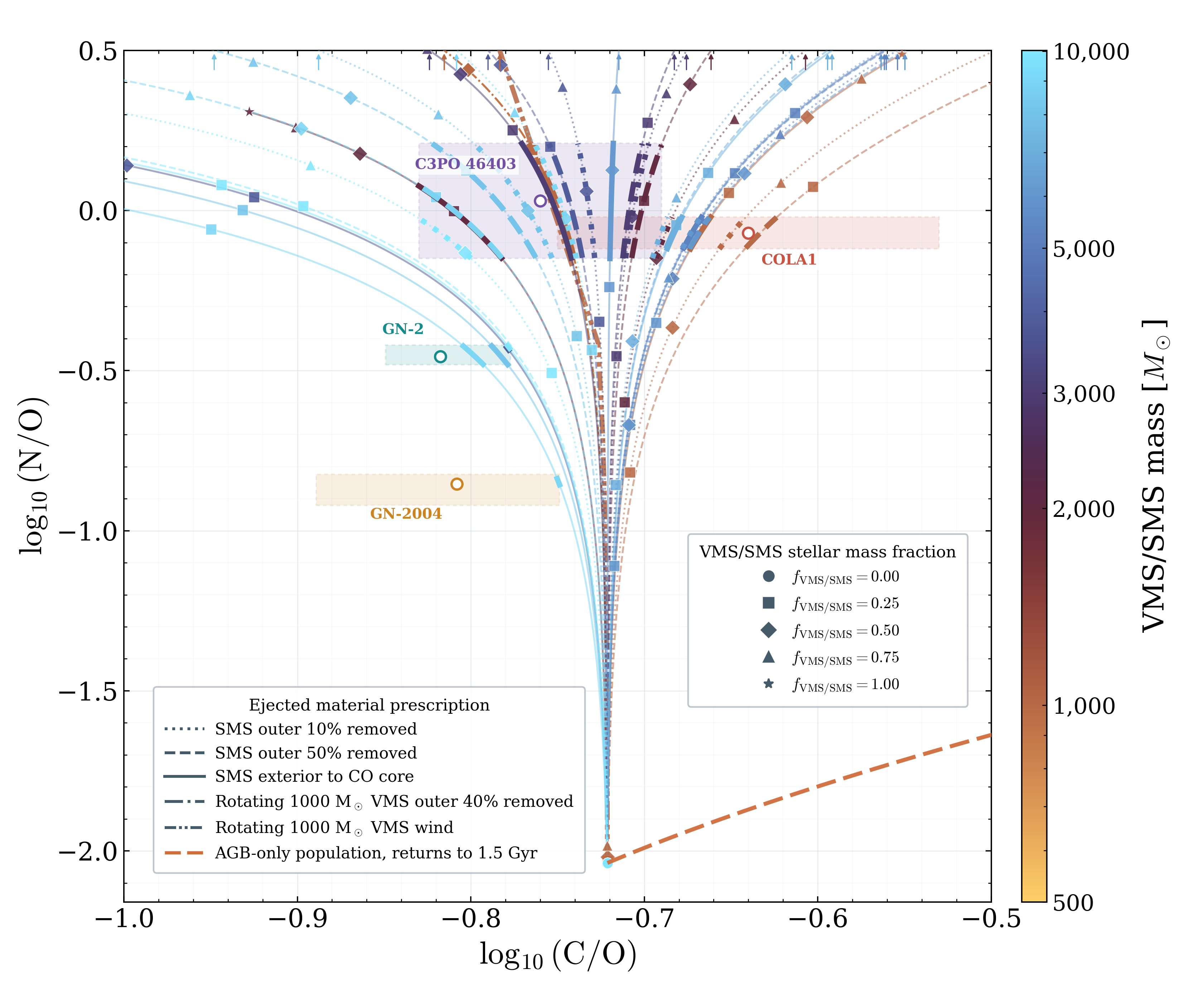}
    \caption{Predicted $\log_{10}(\mathrm{N/O})$ versus $\log_{10}(\mathrm{C/O})$ for mixed populations at 20 Myr. Each curve varies the initial mass allocated to a VMS or SMS source in a \(10^6\,M_\odot\) burst, with the remaining mass residing in the Kroupa population. Line color indicates VMS or SMS mass, line style encodes degree of mass loss, and marker shape indicates the VMS/SMS mass fraction. The dashed red curve shows mixtures of the 20 Myr classical baseline with cumulative AGB ejecta returned by \(1.5\,\mathrm{Gyr}\). Empty circles and shaded regions show the observed ratios and uncertainties for COLA1, C3PO 46403, GN-2, and GN-2004, while thicker curve segments mark the mixed populations that enter the observed regions.}
    \label{fig:reachable_mixtures}
\end{figure}

We show in Figure~\ref{fig:reachable_mixtures} if contamination by VMSs or SMSs in classical populations can produce the abundance ratios observed in nitrogen-rich LRDs.  This map compares N/O and C/O ratios in C3PO 46403, GN-2, GN-2004, and COLA1 \citep{Papovich2026,Tang2026,TorralbaCOLA12026} to those of various stellar populations 20 Myr after a \(10^6\,M_\odot\) starburst.  Here, \(f\) is the fraction of the initial burst mass assigned to the VMS or SMS source in a mixed population so its ejecta are scaled to \(f\times10^6\,M_\odot\), with the remaining mass being assigned to the classical component.  For GN-2 and GN-2004 we derive $\log_{10}({\rm C/O})=\log_{10}({\rm N/O})-\log_{10}({\rm N/C})$ from the reported number ratios and propagate their uncertainties independently.  The curves are traced out as $f$ varies from 0 - 1.  The positive N/O phase in Section 3.2 lasts about 6.5 Myr so this comparison tests whether the observed ratios can be reached after classical massive stars have begun to return oxygen and before the first AGB stars contribute.

At 20 Myr, the classical population by itself is at \(\log_{10}(\mathrm{N/O})=-2.04\), well below LRD N/O values, but mixed populations can reach the observed C/O and N/O regimes. The CO core case reaches all four targets, with first matches at source mass shares of 1.9\% for GN-2004, 4.2\% for GN-2, 7.6\% for C3PO 46403, and 8.3\% for COLA1, or \(1.9 \times 10^4\,M_\odot\) to \(8.3\times10^4\,M_\odot\). Nitrogen masses from this small component are sufficient to bring all four mixed populations into the observed regions.  Even gas enriched by only the 10\% mass cut reaches the C3PO 46403 and COLA1 ratios. At 20 Myr, populations with VMS or SMS ejecta reproduce the observed C/O and N/O ratios in all four targets, with the classical component having already been enriched by oxygen from massive stars.  The AGB-only sequence moves toward higher C/O as its mass share increases, while remaining at \(\log_{10}(\mathrm{N/O})\lesssim-1.6\), well below all four targets. Its position far afield of the observed abundances starkly contrasts with those of the VMS/SMS tracks.

\begin{figure*}[t]
    \centering
    \includegraphics[width=\textwidth]{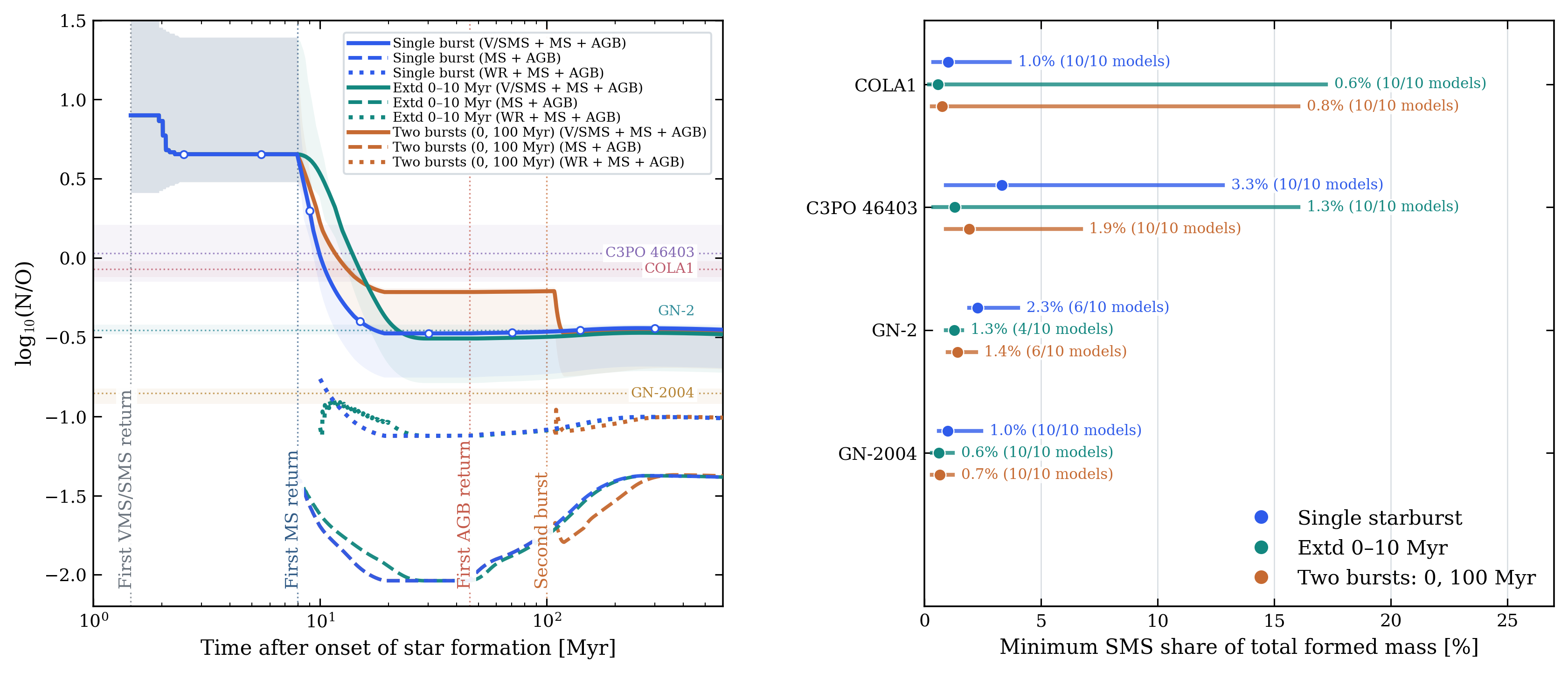}
    \caption{Gas phase \(\log_{10}(\mathrm{N/O})\) histories (left) and minimum SMS mass shares for joint N/O and C/O matches (right) across three star formation histories. In the left panel, colors distinguish the histories, solid curves show the median across 16 VMS/SMS models, and shading shows their spread at a fixed 5\% share of the total formed stellar mass. Dashed and dotted curves show classical and WR inclusive enrichment. Horizontal bands mark observed N/O ranges, and vertical lines mark stellar returns and the second burst. In the right panel, points show the median minimum SMS share among ten \citet{Nandal2025} models that match both ratios within \(600\,\mathrm{Myr}\). Horizontal lines show the range across matching models, and labels give the number of matches out of ten.}
    \label{fig:staggered_star_formation}
\end{figure*}

\begin{figure*}[t]
    \centering
    \includegraphics[width=\textwidth]{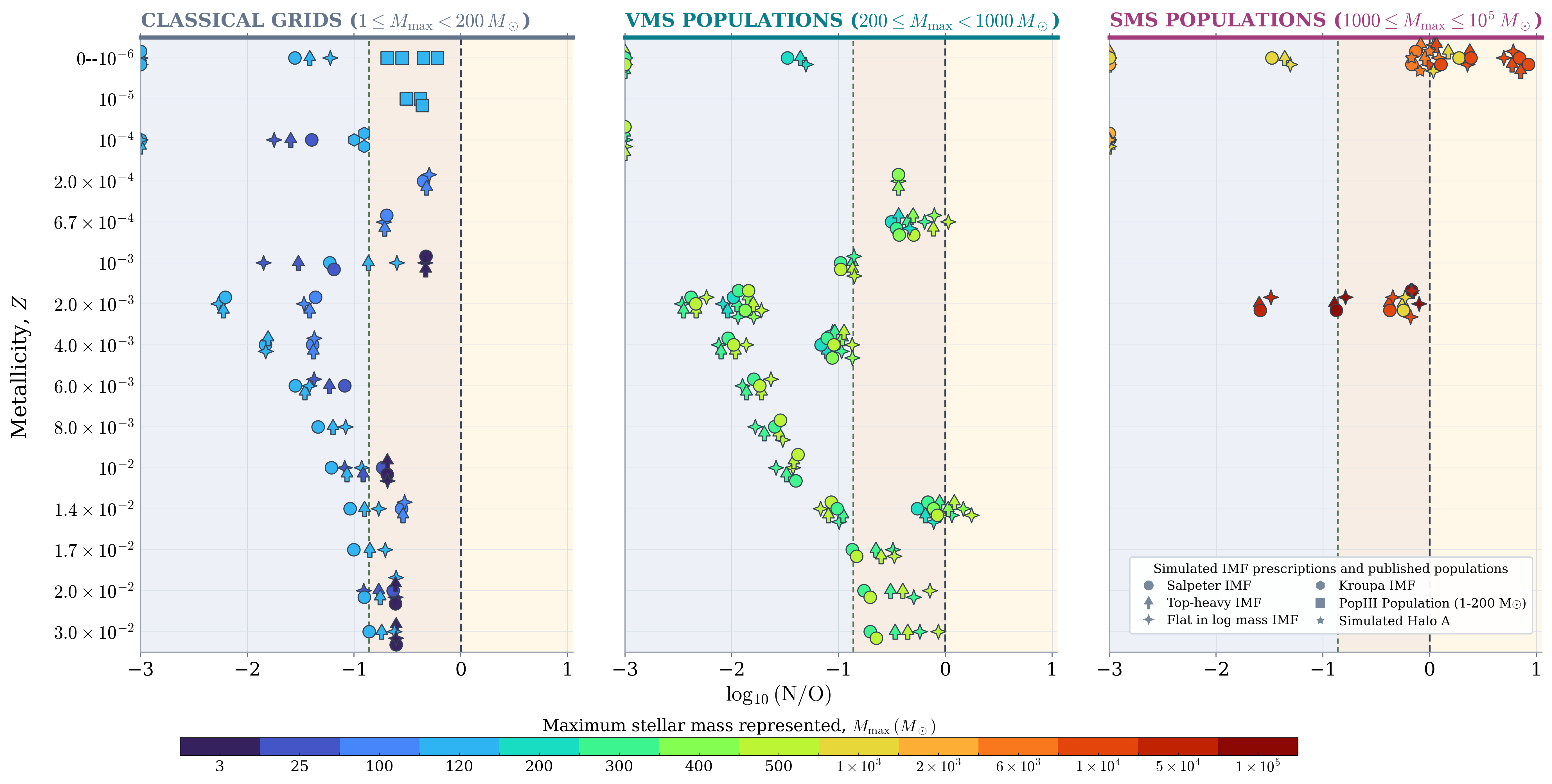}
    \caption{
    IMF-integrated population N/O across metallicity, with classical grids, VMS populations, and SMS populations shown from left to right. Marker shape identifies the IMF prescription and marker color gives the maximum stellar mass included in the integration. The first metallicity bin is $0 < Z < 10^{-6}$; lavender shading marks N/O below solar, peach covers solar N/O to unity, and pale gold marks N/O above unity.
    }
    \label{fig:imf_population_NO}
\end{figure*}

\subsection{Other SF Histories / WR Winds}

Figure~\ref{fig:staggered_star_formation} shows how SF history and WR winds affect N/O in stellar populations when VMS/SMS mass loss is present. In the left panel, color identifies the SF history and line style distinguishes the population: classical Kroupa, Kroupa mixed with VM or SM stars comprising 5\% of the total stellar mass, and Kroupa plus AGB stars and WR winds. The right panel shows how much initial SMS mass is needed for the gas to match each target's observed N/O and C/O ranges simultaneously and how consistently the ten SMS models from \citet{Nandal2025} achieve that match over the three histories.

In all three histories, VMS and SMS ejecta produce an early rise in N/O, with the median reaching 0.90 and remaining near 0.6 until classical massive stars begin to return oxygen at 8 Myr.  The oxygen then drives N/O below zero between 10 and 15 Myr.  At 20 Myr, the single starburst and extended histories have both settled near -0.5, while the two-burst history remains near -0.22 until its second episode lowers N/O to -0.48 by 120 Myr.  The timing changes with SF history, while the early nitrogen enhancement remains tied to VMS and SMS mass loss.  Classical enrichment reaches \(\log_{10}(\mathrm{N/O})=-1.38\) by 600 Myr, consistent with the low N/O found for the Kroupa IMF in our yield analysis above.

The dotted curves in the left panel of Figure~\ref{fig:staggered_star_formation} show N/O histories with reconstructed WR winds alongside classical massive star and AGB returns, while the horizontal bands mark the observed target ranges. These WR histories remain near \(\log_{10}(\mathrm{N/O})=-1.1\) at 20 Myr and -1.0 at 600 Myr, without reaching the high N/O values required by the targets. Relative to classical enrichment alone, the WR contribution raises N/O by about 0.9 dex at 20 Myr but the gas remains below the observed values.  Across the SF histories tested here, WR winds fail to produce the nitrogen enrichment required to match observed N/Os.

To test how the required SMS share varies with SMS mass under a given mass loss prescription, we use the ten Pop III SMS models from \citet{Nandal2025} with masses from 1001 to \(10{,}024\,M_\odot\).  The right panel of Figure~\ref{fig:staggered_star_formation} shows that Pop III SMS models reach the observed joint abundances across all three star formation histories within the 600 Myr search window.  Median minimum SMS mass shares range from 0.6\% to 1.0\% for COLA1, 1.3\% to 3.3\% for C3PO 46403, 1.3\% to 2.3\% for GN-2, and 0.6\% to 1.0\% for GN-2004.  Median first matches occur between 8.5 and 13.3 Myr, while all ten SMS models match COLA1, C3PO 46403, and GN-2004 in each history, and four to six stars match GN-2.  Across the histories and enrichment channels tested here, VMS/SMS enrichment is the only route to observed N/Os while satisfying the joint C/O and N/O constraints.

\subsection{Other IMFs}

\label{sec:discussion}

Figure~\ref{fig:imf_population_NO} shows the evolution of N/O ratios for Salpeter, top heavy, and flat IMFs in the classical component along with different upper mass limits \(M_{\max}\).  Across the metallicities and IMFs considered, the classical populations remain below solar N/O \((\log_{10}(\mathrm{N/O})_\odot=-0.86)\) while including VMS or SMS yields shifts the integrated population toward higher N/O. The color coded \(M_{\max}\) values show that some MESA VMS integrations reach solar N/O once the upper mass limit extends to roughly 200 to \(500\,M_\odot\), reaching +0.36 at \(Z=0.014\) and +0.03 at \(Z=6.7\times10^{-4}\) for individual IMF choices \citep{Higgins2023VMS,Higgins2025VMS}.

SMS populations produce the highest integrated N/O values because their large nitrogen yields remain influential after IMF weighting.  At Pop III, the SMS integrations reach \(\log_{10}(\mathrm{N/O})\) values of 0.35 - 0.92 across Salpeter, top heavy, and flat IMFs, while the classical GENEC integrations reach only -1.55 to -1.22 \citep{Nandal2025}.  At \(Z=0.002\), the Nagele and Umeda SMS integrations reach -0.10 \citep{NageleUmeda2023}. As \(M_{\max}\) approaches the VMS and SMS regimes, IMF weighted N/O rises across the metallicities and IMFs tested here while classical populations remain subsolar. For a given IMF, SMS populations produce the highest N/O, showing that solar or supersolar population ratios require VMS or SMS enrichment, with the strongest enhancement coming from SMSs.

\section{Conclusion}

Early VMS or SMS formation is required to account for the N/O and C/O ratios of the nitrogen-rich LRDs C3PO-46403, GN-2, GN-2004, and COLA1.  As shown in Section~3.2, while there is overlap between the N/O ratios of individual AGB, classical massive, very massive and supermassive stars, the entire enrichment sequence must be considered when determining final N/O ratios for stellar populations because classical massive stars return oxygen before AGB stars begin to enrich the gas.  Thus, even though AGB stars later return \(3.7\) times more nitrogen than massive stars, the classical population only reaches \(\log_{10}(\mathrm{N/O})=-1.41\) by 1.5 Gyr because massive stars have since created nearly ten times more oxygen.  This sequence of events holds in all the VMS/SMS and classical populations, IMFs, SF histories, and WR enrichment schemes tested here:  the SMS or VMS component first produces elevated N/O ratios while classical massive stars, AGB enrichment and WR winds later fail to bring the gas back up to observed N/O values.  It is clear that neither AGB stars nor WR winds can supply the nitrogen required for the large N/O abundance ratios of nitrogen-rich LRDs, it must come from VMSs or SMSs.  Our result firmly establishes at least some LRDs to be sites of SMS formation in the primordial Universe.

\section*{Data Availability}

The machine readable abundance ratio catalog provides the available N/O, C/O, and N/C ratios for the compiled stellar model products, together with their source and ejection metadata, and can be downloaded from the \href{https://github.com/deveshnandal/Stellar_Abundance_Ratios/blob/main/stellar_abundance_ratio_release.zip}{public GitHub repository}.

\begin{acknowledgments}

DN was supported by the Swiss National Science Fund (SNSF) Postdoctoral Fellowship, grant number P500-2235464.   MAL thanks the UAEU for funding via UPAR grant No. G00005454.  FEB acknowledges support from ANID-Chile BASAL CATA FB210003 and FONDECYT Regular 1241005.  Artificial intelligence tools were used during manuscript preparation for producing machine-readable yield tables, spell-checking and formatting assistance. ChatGPT was used to assist with manuscript formatting and preparation of the CSV dataset of stellar abundance ratios compiled from published studies.

\end{acknowledgments}

\bibliographystyle{aasjournalv7}
\bibliography{refs}

\appendix
\setcounter{table}{0}
\renewcommand{\thetable}{A\arabic{table}}

\begin{table}[t]
\centering
\caption{Stellar model grids in the registry, with configuration counts, metallicities, and source-specific rotation and yield information. The table lists 1,083 single star configurations and, separately, 27 population integrated cases.}
\label{tab:model-grids}
{\scriptsize
\setlength{\tabcolsep}{3pt}
\renewcommand{\arraystretch}{1.02}
\begin{tabular}{p{0.29\textwidth}r p{0.29\textwidth}p{0.32\textwidth}}
\hline
Grid and source & $N$ & $Z$ values & Rotation and yield basis \\
\hline
PARSEC v2.0 \citep{Costa2025PARSEC} & 614
& \shortstack[l]{$10^{-11},10^{-6},10^{-4},10^{-3},0.002,0.004,0.006$\\$0.008,0.01,0.014,0.017,0.02,0.03$}
& Nonrotating, $14$--$2000\,M_\odot$; wind and total ejecta counted once per track. \\
GENEC tracks \citep{murphy21,Sibony2024GENEC,Groh2019GENEC,Georgy2013GENEC,Eggenberger2021GENEC,eks12,Yusof2022GENEC,Tsiatsiou2025Fluorine,PattonSukhbold2020} & 154
& \shortstack[l]{$0,10^{-5},4\times10^{-4},0.002$\\$0.006,0.014,0.02$}
& $9$--$120\,M_\odot$; $v_{\rm ini}/v_{\rm crit}=0,0.4$; signed net wind and presupernova products. \\
MESA VMSs \citep{Higgins2023VMS,Higgins2025VMS} & 73
& $0.0002,0.00067,0.002,0.004,0.014$
& Rotation and yield basis follow each source. \\
NuGrid AGB and massive stars \citep{Ritter2018NuGrid,Battino2019NuGrid,Battino2021AGB} & 65
& \shortstack[l]{$0.0001,0.001,0.002,0.006$\\$0.01,0.02,0.03$}
& Nonrotating; 45 AGB and 20 massive star models. \\
Heger and Woosley pair-instability models \citep{hw02} & 19 & $0$
& Nonrotating helium cores; duplicate yield tables counted once. \\
Ohkubo et al. VMSs \citep{ohk06} & 13 & $0$
& $500$ and $1000\,M_\odot$; outcomes grouped by progenitor. \\
Chen et al. general relativistic instability supernova \citep{chen14b} & 1 & $0$
& One $55{,}500\,M_\odot$ Population III progenitor. \\
Metal enriched pair-instability and core-collapse models \citep{UmedaNagele2024MetalPISN} & 49
& $0.00141,0.00282,0.0047$
& $300$--$500\,M_\odot$; $v_i/v_K=0,0.1,0.2,0.3$. \\
Rapidly rotating Population III GENEC stars \citep{Nandal2026RapidPopIII} & 20 & $0$
& $5$--$200\,M_\odot$; $v_{\rm ini}/v_{\rm crit}=0.7$. \\
Rotating Population III VMSs \citep{Nandal2026RotatingVMS} & 7 & $0$
& $500$ and $1000\,M_\odot$; $v_{\rm ini}/v_{\rm crit}=0.1$ or $0.4$; tracks and stripping profiles. \\
\hline
\multicolumn{4}{l}{\textit{SMS models}} \\
Nagele et al. Population III SMS \citep{nag22} & 5 & $0$
& Nonrotating; $26{,}000$--$30{,}000\,M_\odot$; pulsation and instability ejecta. \\
Nagele and Umeda metal enriched SMS \citep{NageleUmeda2023} & 4 & $0.002$
& Nonrotating; $10^3$--$10^5\,M_\odot$. \\
Nandal et al. $3000\,M_\odot$ SMS \citep{nan24a} & 3
& $0,10^{-6},0.014$
& No rotation reported; ejection above the CO core. \\
Nandal et al. GENEC SMS Table 1 \citep{NandalRegan2024} & 11 & $0$
& Final masses $491$--$6127\,M_\odot$; prescribed layer ejection. \\
Nandal et al. SMS ejection models \citep{Nandal2025} & 10 & $0$
& Final masses $1001$--$10{,}024\,M_\odot$; source defined ejection cuts. \\
Rotating GENEC SMS tracks \citep{Nandal2025b} & 30 & $0$
& $1000$--$10{,}000\,M_\odot$; $v_{\rm ini}/v_{\rm crit}=0.01,0.05,0.10$. \\
Pulsating SMS models \citep{NandalBauer2026} & 5
& \shortstack[l]{$0,1.4\times10^{-7},1.4\times10^{-6}$\\$1.4\times10^{-5},1.4\times10^{-4}$}
& Nonrotating; pulsation driven ejection near $10^5\,M_\odot$. \\
\hline
Total single star configurations & 1083 & 25 distinct $Z$ values & $Z=0$ to $0.03$ \\
\hline
\multicolumn{4}{l}{\textit{Population integrated cases, listed separately}} \\
Rapid rotation GENEC IMF cases \citep{NandalSibony2024} & 24
& $0,10^{-5},4\times10^{-4},0.002,0.006,0.014$
& Two IMFs and two ejection cuts; $v_{\rm ini}/v_{\rm crit}=0.7$ at $Z=0$ and $0.4$ at enriched $Z$. \\
GENEC supermassive star halo cases \citep{NandalRegan2024} & 3 & $0$
& Integrated halo compositions for three ejection prescriptions. \\
\hline
\end{tabular}}
\end{table}


\end{document}